\documentclass[final,5p,times,twocolumn,nopreprintline]{elsarticle}
\usepackage[T1]{fontenc}
\usepackage{amsmath,amssymb,microtype,graphicx}
\usepackage{tikz,pgfplots}
\usetikzlibrary{decorations.pathmorphing,decorations.markings,arrows.meta}
\pgfplotsset{compat=1.18}
\usepackage[colorlinks=true,linkcolor=blue,citecolor=blue,urlcolor=blue]{hyperref}
\biboptions{numbers,sort&compress}
\journal{Physics Letters B}
\newcommand{\IdealInformation}{0.142188}
\newcommand{\OneDeficit}{8.36\times 10^{-5}}
\newcommand{\OneShapeEvents}{2.52\times 10^{10}}
\newcommand{\OneFBEvents}{1.25\times 10^{11}}
\newcommand{\OnePolarization}{1.67\times 10^{-5}}

\newcommand{\ThreeDeficit}{1.03\times 10^{-6}}
\newcommand{\ThreeShapeEvents}{1.65\times 10^{14}}

\newcommand{\ThreePolarization}{2.06\times 10^{-7}}

\newcommand{\FiveDeficit}{1.34\times 10^{-7}}
\newcommand{\FiveShapeEvents}{9.83\times 10^{15}}

\newcommand{\FivePolarization}{2.67\times 10^{-8}}

\newcommand{\EightyDeficit}{2.04\times 10^{-12}}
\newcommand{\EightyShapeEvents}{4.22\times 10^{25}}
\newcommand{\EightyFBEvents}{2.10\times 10^{26}}
\newcommand{\EightyPolarization}{4.08\times 10^{-13}}

\hypersetup{pdftitle={Polarised Muon Decay and the Parity-Based Alternative to Invisible Axions},pdfauthor={Claudio Coriano and Paul H. Frampton}}
\begin{document}
\begin{frontmatter}
\title{\textbf{Polarised Muon Decay and the Parity-Based\\Alternative to Invisible Axions}}
\author[a,b,c]{Claudio Corian\`o}
\author[a]{Paul H. Frampton}
\affiliation[a]{organization={Dipartimento di Matematica e Fisica, Universit\`a del Salento},
 addressline={Via Arnesano},city={Lecce},postcode={73100},country={Italy}}
\affiliation[b]{organization={INFN Sezione di Lecce},
 addressline={Via Arnesano},city={Lecce},postcode={73100},country={Italy}}
\affiliation[c]{organization={CNR-Nanotec},city={Lecce},country={Italy}}
\begin{abstract}
Polarised muon decay provides a low-energy test of the right-handed charged currents motivated by parity-based solutions of the strong-CP problem. We examine the naturalness and axion-quality considerations motivating a parity-based alternative to invisible axions, separating the mass-hierarchy criterion from the assumptions needed for an open right-handed decay channel. A doublet universal-seesaw model with protected light Dirac neutrinos supplies an explicit reference realisation. In the unmixed vector limit, a right-handed contribution leaves the isotropic Michel spectrum unchanged and reduces the angular coefficient $\xi$. We derive the ideal energy--angle information, the exact degeneracy with source polarisation, and the scaling $N\propto M_{W_R}^{8}$. At equal couplings and unit light-state sums, a nominal five-standard-deviation reach at $80\,\mathrm{TeV}$ requires at least $\EightyShapeEvents$ ideal accepted decays in this analysis, with known unit source polarisation. We adopt this statistical minimum as the reference sample; finite polarisation and detector uncertainties increase the requirement. Final-state helicity information is examined with its Standard Model radiative background. Thermal-history and radiative strong-CP conditions remain explicit. The results define a restricted phenomenological analysis, not a detector forecast or a unique experimental discriminator between parity and axion mechanisms.
\end{abstract}
\end{frontmatter}
\section{Introduction}
Polarised muon decay tests whether the charged weak interaction contains a right-handed component in addition to the Standard Model left-handed current. Its energy, angular and spin distributions can resolve chiral information that an inclusive lifetime cannot supply. The central phenomenological questions are the size of the predicted deviation, its distinction from imperfect source polarisation, and the accessible neutrino spectrum.

A parity-based solution of the strong-CP problem provides the motivation considered here. A conservatively natural hierarchy has been proposed as a reason to favour a right-handed weak sector over an invisible-axion construction~\cite{FramptonAxion}. We examine the experimental consequence of that argument through a specified muon-decay amplitude. We distinguish the proposed hierarchy criterion from a measured mass bound and the existence of a right-handed gauge boson from the existence of an open right-handed decay channel.

The established energy--angle measurements include TWIST at TRIUMF~\cite{TWIST}; the PSI HIMB science case discusses prospects and the importance of systematic control~\cite{HIMB}. We derive the ideal statistical information and its polarisation degeneracy, then assess whether final-state helicity measurements provide another observable direction. A doublet universal-seesaw model with protected Dirac neutrinos supplies an explicit realisation. Its thermal history, direct searches and radiative strong-CP consistency are retained as conditions on that example rather than assumed to be satisfied.

\section{Axions and parity in the strong-CP problem}
High-precision weak measurements have been proposed as an experimental consequence of preferring a parity-based solution of strong CP to an invisible axion~\cite{FramptonAxion}. The proposal separates into a symmetry argument, a naturalness criterion and a phenomenological test. The symmetry can explain why the physical QCD angle is small. The naturalness criterion selects a range of symmetry-breaking scales. The weak-decay amplitude then determines whether that range is experimentally accessible; the first two steps alone do not determine a Michel deficit.

In the convention used here,
\begin{equation}
 \mathcal L_\theta=\frac{g_s^2\theta_{\rm QCD}}{32\pi^2}
 G^a_{\mu\nu}\widetilde G^{a\mu\nu},\qquad
 \bar\theta=\theta_{\rm QCD}+\arg\det(\mathcal M_u\mathcal M_d).
\end{equation}
The topological density is parity odd. Restricting the bare angle through parity must be accompanied by control of the determinant phase, including heavy coloured fermions. In a softly broken parity universal-seesaw construction, the first nonzero strong-CP contribution arises at two loops, whereas a weak contribution to the neutron electric dipole moment can occur at one loop~\cite{BabuMohapatra}. The small angle estimated in that construction is not an all-model prediction. Vacuum phases, heavy thresholds and the singlet flavour texture must still be specified. This requirement is retained below rather than replacing the physical angle by its bare gluonic part.

The Peccei--Quinn mechanism instead promotes the relevant angle to a dynamical field~\cite{PecceiQuinn}. With the QCD anomaly normalised into the decay constant, write
\begin{equation}
 \begin{aligned}
 \theta_{\rm eff}&=\bar\theta+\frac{a}{f_a},\qquad m_a^2f_a^2=\chi_{\rm QCD},\\
 V_{\rm QCD}(a)&\simeq\chi_{\rm QCD}\big[1-\cos\theta_{\rm eff}\big].
 \end{aligned}
\end{equation}
The displayed potential is a useful leading-harmonic representation near its CP-conserving minimum; the curvature relation defines the zero-temperature QCD susceptibility. It shows how a large $f_a$ produces a small axion mass and weak couplings while dynamically relaxing the angle. The historically excluded electroweak-scale axion and invisible constructions with a much larger symmetry-breaking scale are different phenomenological regimes.

The criterion advanced in Ref.~\cite{FramptonAxion} regards a positive nonzero dimensionless parameter as conservatively natural in the interval $10^{-3}\leq x\leq10^3$, unless a symmetry explains its size. Taking $f_a$ relative to the weak scale as the relevant ratio, the paper objects to the large hierarchy in invisible-axion models. This is a specified criterion on scales. It should be distinguished from technical naturalness: an approximate shift symmetry can protect a small pseudoscalar mass. Likewise, an axion-like particle need not relax the QCD angle at all. The coexistence of a QCD axion and an additional ultralight pseudoscalar is explicit in Ref.~\cite{CF}. We use the hierarchy argument to motivate a parity test without interpreting every light pseudoscalar as a finely cancelled parameter.

A separate issue is axion quality. If a scalar carrying the approximate symmetry admits an explicitly symmetry-breaking operator $c_d\Phi^d/M_{\rm Pl}^{d-4}$, $d>4$, a phase in that coefficient can displace the QCD minimum. Up to field-normalisation and phase factors, the displacement scales as
\begin{equation}
 |\delta\bar\theta|\sim
 \frac{d|c_d|f_a^d}{M_{\rm Pl}^{d-4}\chi_{\rm QCD}}
 |\sin\delta_d|.
\end{equation}
The operator content, $f_a$ and phase determine the required suppression. The concern emphasised in Ref.~\cite{FramptonAxion} is therefore substantive, but a bound on one dimension-five coefficient is not universal across axion completions. This sensitivity and gauge-protected realisations are analysed in Ref.~\cite{Holman}. Assessing parity and axion mechanisms on common terms requires their respective radiative and higher-dimensional corrections, rather than just their particle masses.

For the charged-boson hierarchy define
\begin{equation}
 r_{\rm LR}\equiv\frac{M_W}{M_{W_R}}.
\end{equation}
The proposal $r_{\rm LR}\geq10^{-3}$ implies $M_{W_R}\lesssim80\,\mathrm{TeV}$ for $M_W\simeq80\,\mathrm{GeV}$. This is a mass-ratio prior, not a consequence of the gauge group or a bound on independent mass-squared parameters. Equal gauge couplings identify it with $v_L/v_R$ in the doublet model. The scalar construction of Ref.~\cite{FramptonAxion} breaks parity softly through unequal real quadratic terms; our reference model adopts that choice. It should not be described as a demonstration of purely spontaneous breaking of an exactly parity-invariant potential.

The reference model also makes an additional choice not fixed by the axion argument: protected light Dirac neutrinos. Neither the proposed mass interval for vector-like partners nor the mass of $W_R$ establishes that a right-handed neutrino channel is kinematically open in muon decay. We specify that spectrum explicitly. The symmetry enforcing the Dirac nature of these states does not by itself explain their small masses. The small neutrino Yukawa couplings and their radiative stability require a separate hierarchy mechanism or symmetry argument in the full LR theory. Our illustrative spectrum is therefore not a demonstrated solution of all the fermion-hierarchy requirements of the proposed naturalness criterion. In the open, unmixed vector limit the rate fraction is proportional to $r_{\rm LR}^4$, not $r_{\rm LR}^2$. This supplies a quantitative test of the suggested experiment. A detected Michel deviation would establish a nonstandard interaction only after experimental and theoretical uncertainties were controlled; by itself it would neither uniquely select the parity solution of strong CP nor rule out an axion that coexists with it.

\section{A left--right gauge framework}
We adopt the conventional left--right gauge structure~\cite{MP,SM}, including the spectator colour group,
\begin{equation}
 G_{\rm LR}=SU(3)_c\times SU(2)_L\times SU(2)_R\times U(1)_{B-L}.
\end{equation}
For each generation the ordinary fermions transform as
\begin{align}
 Q_L&\sim(3,2,1,\tfrac13),& Q_R&\sim(3,1,2,\tfrac13),\\
 L_L&\sim(1,2,1,-1),& L_R&\sim(1,1,2,-1),
\end{align}
where $L_R=(\nu_R,e_R)^T$. Electric charge is $Q_{\rm em}=T_L^3+T_R^3+t_{BL}$, with $t_{BL}=(B-L)/2$. The labels $L$ and $R$ denote chirality and weak representations in the same spacetime. No extra dimension or geometrical separation is required.

Generalised parity exchanges the sectors together with ordinary spatial inversion, $Q_L(t,\mathbf x)\leftrightarrow\gamma^0Q_R(t,-\mathbf x)$, and similarly for leptons. It exchanges $W_L$ and $W_R$ with the vector transformation signs. The common Abelian field $X_\mu$ couples as
\begin{equation}
 \mathcal L_X=g_BX_\mu\sum_{f,\chi=L,R}
 t_{BL,f}\bar f\gamma^\mu P_\chi f,
 \qquad P_{L,R}=\frac{1\mp\gamma_5}{2}.
\end{equation}
This Abelian interaction introduces no new charge for an ordinary fermion. Its gauge couplings obey the parity relations at the symmetry scale; running and threshold effects must be treated when comparing low-energy parameters.

The gauge group alone does not specify the scalar or neutrino sector. The conventional bidoublet and triplet realisation can generate heavy Majorana neutrinos. A doublet realisation with $\chi_L\sim(1,2,1,+1)$ and $\chi_R\sim(1,1,2,+1)$ instead admits universal-seesaw mass generation through additional vector-like fermions~\cite{Dcruz}. We use the doublet breaking pattern to display an explicit charged--neutral mass relation, without transferring its spectrum to the triplet model. Writing $\langle\chi_{L,R}^0\rangle=v_{L,R}/\sqrt2$ and taking $v_R\gg v_L$ gives, at leading order,
\begin{equation}
 M_{W_R}=\frac{g_Rv_R}{2},\qquad
 M_{Z_R}=\frac{\sqrt{g_R^2+g_B^2}\,v_R}{2},\qquad
 \frac1{g_Y^2}=\frac1{g_R^2}+\frac1{g_B^2}.
 \label{eq:masses}
\end{equation}
Thus the two heavy vector masses cannot be chosen independently in this realisation. The doublet-only scalar content gives no tree-level $W_L$--$W_R$ mixing; other realisations can generate it.

At the same order, setting $D=\sqrt{g_R^2+g_B^2}$, the neutral fields are
\begin{equation}
 B_Y=\frac{g_BW_R^3+g_RX}{D},\qquad
 Z_R=\frac{g_RW_R^3-g_BX}{D}.
\end{equation}
The heavy state couples to $(g_R^2T_R^3-g_B^2t_{BL})/D$. In particular,
\begin{equation}
 g_{\mu L}^{Z_R}=\frac{g_B^2}{2D},\qquad
 g_{\mu R}^{Z_R}=\frac{g_B^2-g_R^2}{2D},\qquad
 g_{\mu A}^{Z_R}=\frac{g_{\mu R}^{Z_R}-g_{\mu L}^{Z_R}}2
 =-\frac{g_R^2}{4D}.
 \label{eq:axial}
\end{equation}
Even though the $B-L$ gauge eigenstate is vectorial for charged leptons, its physical heavy neutral combination is generally axial as well as vectorial.

\section{A scalar and Dirac-neutrino realisation}
We now select the doublet branch rather than leaving the scalar and neutrino sectors unspecified. In addition to the ordinary doublets, introduce three vector-like copies of $U\sim(3,1,1,4/3)$, $D\sim(3,1,1,-2/3)$, $E\sim(1,1,1,-2)$ and $N\sim(1,1,1,0)$. The representation labels follow the ordering used above. Impose an exact lepton triality under which all ordinary leptons, $E$ and $N$ have charge one modulo three, while quarks and scalars are neutral. The Yukawa interactions and Dirac singlet masses preserve this symmetry, whereas Majorana bilinears carry charge two and are forbidden. This is an additional symmetry assumption; it does not follow from the LR gauge group.

At a common reference scale the parity-related Yukawa interactions have the form
\begin{align}
 -\mathcal L_Y={}&\bar Q_LY_u\widetilde\chi_LU_R+
 \bar Q_RY_u\widetilde\chi_RU_L+
 \bar Q_LY_d\chi_LD_R+\bar Q_RY_d\chi_RD_L\nonumber\\
 &+\bar L_LY_e\chi_LE_R+\bar L_RY_e\chi_RE_L+
 \bar L_LY_\nu\widetilde\chi_LN_R+
 \bar L_RY_\nu\widetilde\chi_RN_L\nonumber\\
 &+
 \sum_{F=U,D,E,N}\bar F_LM_FF_R+\mathrm{h.c.},
\end{align}
with Hermitian $M_F$ and $\widetilde\chi=i\sigma_2\chi^*$. Parity breaking is confined at tree level to real dimension-two scalar parameters. We take
\begin{equation}
 V=-\mu_L^2\chi_L^\dagger\chi_L-\mu_R^2\chi_R^\dagger\chi_R
 +\lambda\big[(\chi_L^\dagger\chi_L)^2+(\chi_R^\dagger\chi_R)^2\big]
 +\kappa(\chi_L^\dagger\chi_L)(\chi_R^\dagger\chi_R).
 \label{eq:potential}
\end{equation}
The soft term $\mu_L^2-\mu_R^2$ permits $v_R\gg v_L>0$. Stationarity requires $\mu_L^2=\lambda v_L^2+\kappa v_R^2/2$ and $\mu_R^2=\lambda v_R^2+\kappa v_L^2/2$. The radial scalar mass matrix is
\begin{equation}
 \mathcal M_h^2=\begin{pmatrix}2\lambda v_L^2&\kappa v_Lv_R\\
 \kappa v_Lv_R&2\lambda v_R^2\end{pmatrix}.
\end{equation}
For our choice $\lambda>0$ and $2\lambda>|\kappa|$, the quartic form is positive definite and the stationary point with both nonzero vacuum expectation values is the tree-level minimum. The two neutral vacuum phases can be removed by gauge transformations; there is no physical vacuum CP phase in this doublet-only scalar sector. These statements concern the tree potential and do not replace a running vacuum-stability analysis.

For each fermion sector write $U_{fL}^\dagger\mathcal M_fU_{fR}=\widehat m_f$, where
\begin{equation}
 \mathcal M_f=\begin{pmatrix}0&Y_fv_L/\sqrt2\\Y_f^\dagger v_R/\sqrt2&M_F\end{pmatrix},
 \qquad f=u,d,e,\nu.
 \label{eq:commonfermion}
\end{equation}
We use the aligned reference texture
\begin{equation}
 \begin{aligned}
 Y_u&=\widehat y_u,& Y_d&=V\widehat y_d,\\
 Y_e&=\widehat y_e,& Y_\nu&=U\widehat y_\nu,\\
 M_F&=M\mathbf1.
 \end{aligned}
 \label{eq:alignment}
\end{equation}
Here $V$ carries the CKM phase and $U$ is an illustrative PMNS matrix. This is a restricted flavour choice, not a generic prediction of universality or parity. After a unitary flavour rotation each mass matrix reduces to three real $2\times2$ blocks $(\begin{smallmatrix}0&a_i\\b_i&M\end{smallmatrix})$, with $a_i=y_iv_L/\sqrt2$ and $b_i=y_iv_R/\sqrt2$. Given a desired light singular value $m_i$, the Yukawa coupling is obtained exactly from
\begin{equation}
 p y_i^4-m_i^2 k y_i^2+m_i^4-m_i^2M^2=0,
 \qquad p=\frac{v_L^2v_R^2}{4},\qquad k=\frac{v_L^2+v_R^2}{2}.
 \label{eq:yexact}
\end{equation}
The heavy singular value is $\sqrt{M^2+k y_i^2-m_i^2}$ for the positive solution. We retain the exact mixing angles, including the top sector, for which an expansion in $Y_uv_R/M$ is inappropriate.

Let $\Pi=\operatorname{diag}(1,1,1,0,0,0)$ project onto ordinary doublets. The complete charged matrices are $\mathbb V_A=U_{uA}^\dagger\Pi U_{dA}$ and $\mathbb K_A=U_{eA}^\dagger\Pi U_{\nu A}$. Their light blocks need not be unitary. For any neutral gauge generator $T_A$, its physical coupling is $U_{fA}^\dagger T_AU_{fA}$; scalar couplings follow by rotating $\partial\mathcal M_f/\partial v_L$ and $\partial\mathcal M_f/\partial v_R$. Thus neutral couplings, charged couplings and scalar vertices come from the same rotations. In the texture~\eqref{eq:alignment}, light-light neutral and scalar couplings are diagonal within each charge sector, even though $V$ is complex. In particular, light-light charged-lepton flavour-changing neutral couplings vanish at tree level in this texture. Charged-current loop contributions need not vanish.

In the neutral basis $(W_L^3,W_R^3,X)$ we diagonalise
\begin{equation}
 \mathcal M_0^2=\frac14\begin{pmatrix}
 g_L^2v_L^2&0&-g_Lg_Bv_L^2\\
 0&g_R^2v_R^2&-g_Rg_Bv_R^2\\
 -g_Lg_Bv_L^2&-g_Rg_Bv_R^2&g_B^2(v_L^2+v_R^2)
 \end{pmatrix}.
 \label{eq:exactneutral}
\end{equation}
The photon is massless and the other eigenstates are denoted $Z_1,Z_2$. Both poles are retained when matching low-energy neutral operators. The tree charged matrix is diagonal. Radiative $W_L$--$W_R$ mixing is a separate correction and is not implicitly set to zero at every order by the absence of a bidoublet.

\section{Charged currents and polarised muon decay}
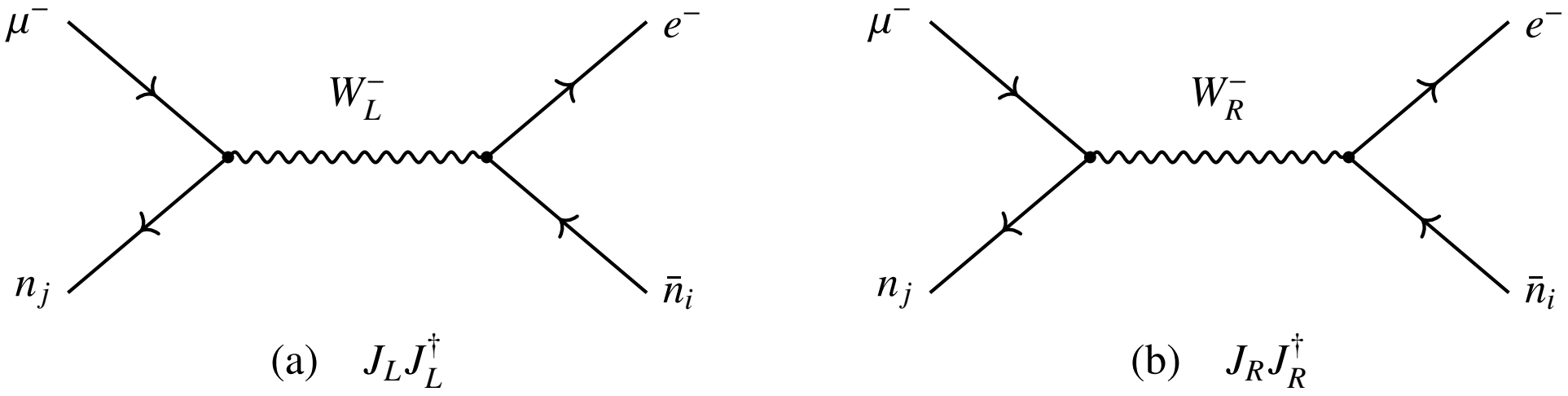
\begin{figure*}[t]
\centering
\begin{tikzpicture}[x=1cm,y=1cm,
 fermion/.style={thick,postaction={decorate},decoration={markings,mark=at position .55 with {\arrow{>}}}},
 vector/.style={thick,decorate,decoration={snake,amplitude=1.2pt,segment length=5pt}}]
\foreach \shift/\chir/\panel in {0/L/{(a)},7/R/{(b)}}{
 \begin{scope}[xshift=\shift cm]
 \draw[fermion] (-1.3,1.1) node[left] {$\mu^-$} -- (0,0);
 \draw[fermion] (0,0) -- (-1.3,-1.1) node[left] {$n_j$};
 \draw[vector] (0,0) -- (2.1,0) node[midway,above=5pt] {$W^-_{\chir}$};
 \draw[fermion] (2.1,0) -- (3.4,1.1) node[right] {$e^-$};
 \draw[fermion] (3.4,-1.1) node[right] {$\bar n_i$} -- (2.1,0);
 \fill (0,0) circle (1.4pt);\fill (2.1,0) circle (1.4pt);
 \node at (1.05,-1.65) {\panel\quad $J_{\chir}J_{\chir}^{\dagger}$};
 \end{scope}
}
\end{tikzpicture}
\caption{Tree charged-current amplitudes for $\mu^-\to e^-n_j\bar n_i$ in the specified left--right model. The neutrino labels denote physical Dirac mass eigenstates and each vertex carries the appropriate $K^A$ rotation. Panels (a) and (b) select opposite final helicities in the massless, unmixed limit. Their charge conjugates give the positron distribution used in the text. The right-handed channel is available because the specified spectrum contains light Dirac partners; the heavy neutral states remain off shell. Mixed-current amplitudes require charged-vector mixing or other specified corrections.}
\label{fig:muongraphs}
\end{figure*}

The charged-current matrices for ordinary muon decay are the lepton rotations $\mathbb K_A$ of the specified fermion spectrum. Figure~\ref{fig:muongraphs} displays the left- and right-handed tree amplitudes for $\mu^-$ decay; the measured positron distribution below is their charge conjugate.

The gauge structure introduces left- and right-handed lepton currents, with projectors $P_{L,R}=(1\mp\gamma_5)/2$. In a neutral-fermion mass basis $n_i$, write
\begin{equation}
 J_A^\alpha=\sum_{\ell,i}\overline{\ell}\gamma^\alpha P_A
 K^A_{\ell i} n_i,\qquad A=L,R,
\end{equation}
where $K^L$ and $K^R$ include the mixing factors relevant to the accessible and inaccessible neutral states. The interaction is
\begin{equation}
 \mathcal L_{\rm cc}=\frac{1}{\sqrt2}
 (g_L W^-_{L\alpha}J_L^\alpha+g_R W^-_{R\alpha}J_R^\alpha)
 +\mathrm{h.c.}
\end{equation}
Equality $g_L=g_R$ is a benchmark assumption, not a consequence that we impose throughout the analysis. The scalar sector determines the symmetry-breaking pattern, the charged-boson masses, and their mixing. Its exchange contributions must either be included or explicitly taken to decouple; the vector benchmarks below adopt the latter choice.

Let $W^-_A=\sum_{a=1,2}R_{Aa}W^-_a$, where $R$ is unitary, $M_1\simeq M_W$, and $M_2$ is the heavier mass. At momenta small relative to both masses, integration of the charged bosons gives
\begin{equation}
 \mathcal L_{\rm eff}=-\sum_{A,B} \mathcal C_{AB}J_A^\alpha J^\dagger_{B\alpha},
 \qquad \mathcal C_{AB}=\frac{g_Ag_B}{2}\sum_a
 \frac{R_{Aa}R^*_{Ba}}{M_a^2}.
 \label{eq:chargedmatching}
\end{equation}
For a mixing angle $\zeta$, the diagonal coefficients are
\begin{align}
 \mathcal C_{LL}&=\frac{g_L^2}{2}\left(\frac{\cos^2\zeta}{M_1^2}
 +\frac{\sin^2\zeta}{M_2^2}\right),\\
 \mathcal C_{RR}&=\frac{g_R^2}{2}\left(\frac{\sin^2\zeta}{M_1^2}
 +\frac{\cos^2\zeta}{M_2^2}\right),
\end{align}
whereas $\mathcal C_{LR}=\mathcal C_{RL}^*$ has magnitude
\begin{equation}
 |\mathcal C_{LR}|=\frac{g_Lg_R}{2}|\sin\zeta\cos\zeta|
 \left|\frac1{M_1^2}-\frac1{M_2^2}\right|.
\end{equation}
Its phase depends on the charged-boson rotation convention. Equation~\eqref{eq:chargedmatching}, together with the neutral mixing factors and phase space, specifies the vector contribution to the decay amplitude. A fit must not identify all of these effects with a single positive ``right-handed fraction.''

If right-handed neutral fermions are effectively massless on the muon scale, the right-handed channel is open and can be represented by conventional Michel coefficients. If neutral masses are appreciable and their sum lies below $m_\mu-m_e$, threshold suppression and spectral distortions require an explicit massive calculation. A fit restricted to the usual massless Michel functions need not capture those distortions. If the predominantly right-handed states are too heavy, their on-shell channels are closed. Residual effects then depend on charged-boson mixing, neutral-fermion mixing into light states, and possible loop contributions. The unsuppressed light-neutrino benchmark cannot be used for that regime. Dirac and Majorana spectra must also be distinguished when constructing amplitudes, including the treatment of identical neutral final states.

\subsection{Michel observables and the light-neutrino limit}
The established precision reference for the principal energy--angle parameters is TWIST at TRIUMF. Its final results are
\begin{align}
 \rho&=0.74977\pm0.00012_{\rm stat}\pm0.00023_{\rm syst},\\
 \delta&=0.75049\pm0.00021_{\rm stat}\pm0.00027_{\rm syst},\\
 P_\mu^\pi\xi&=1.00084\pm0.00029_{\rm stat}
 {}^{+0.00165}_{-0.00063}{}_{\rm syst}.
\end{align}
These results constrain, rather than establish, right-handed currents. Their model-dependent interpretation in terms of a heavy charged boson assumes accessible light neutrinos~\cite{TWIST}. Fitted central values above one must be interpreted with the physical parameter domain and measurement uncertainties.

For effectively massless neutrinos and neglecting the electron mass and radiative corrections, the spin-summed positron distribution can be written
\begin{equation}
 \begin{aligned}
 \frac{d^2\Gamma}{dx\,dc}\propto x^2\bigg\{&3(1-x)+\frac{2\rho}{3}(4x-3)\\
 &+P_\mu\xi c\left[1-x+\frac{2\delta}{3}(4x-3)\right]\bigg\}.
 \end{aligned}
 \label{eq:michel}
\end{equation}
where $x=2E_e/m_\mu$, $c=\cos\theta$, and the angle is relative to the positive-muon polarisation. The electron-mass term contains $\eta$ and must be restored in precision work. The Standard Model tree-level values are $\rho=\delta=3/4$, $\eta=0$, and $\xi=1$~\cite{PDG}. The Michel coefficient $\xi$ is a bilinear combination of four-fermion amplitudes; it is not generally the coefficient of $A$ in a fundamental current written as $V-\xi A$. Equation~\eqref{eq:michel} exposes an essential experimental fact: the angular spectrum determines a product involving polarisation.

Consider first a restricted benchmark with $\zeta=0$, decoupled scalar exchange, massless Dirac neutrinos, and complete light-state sums with unit normalisation for both charged-lepton flavours. The left and right channels have orthogonal final helicities and do not interfere in this limit. Define the amplitude ratio and rate ratio
\begin{equation}
 \epsilon_R=\frac{g_R^2}{g_L^2}\frac{M_1^2}{M_2^2},
 \qquad r=|\epsilon_R|^2.
\end{equation}
Parity conjugation reverses the sign of the spin-dependent distribution while preserving its isotropic part. Adding the two channels and normalizing their sum therefore gives
\begin{equation}
 \rho=\delta=\frac34,\qquad \eta=0,\qquad
 \xi=\frac{1-r}{1+r},\qquad
 D_\mu\equiv1-\xi=\frac{2r}{1+r}.
 \label{eq:deficit}
\end{equation}
In particular, $D_\mu\simeq2(g_R/g_L)^4(M_1/M_2)^4$ for $r\ll1$. These relations are benchmark results, not universal identities for the left--right model. Gauge-boson mixing, incomplete light-state sums, and neutral masses change the matching and can open additional observable directions.

In the actual common spectrum, the light-state sums are calculable and need not be unity. Define
\begin{equation}
 s_{\ell A}=\sum_{i\in\mathrm{light}}|K^A_{\ell i}|^2,
 \qquad r_{\rm light}=\left|\frac{\mathcal C_{RR}}{\mathcal C_{LL}}\right|^2
 \frac{s_{eR}s_{\mu R}}{s_{eL}s_{\mu L}}.
 \label{eq:lightsums}
\end{equation}
For negligible light-neutrino masses, vanishing charged-vector mixing and negligible scalar amplitudes, Eq.~\eqref{eq:deficit} continues to hold with $r=r_{\rm light}$. This relation connects the analytical sensitivity benchmark to the exact rotations used in the common-spectrum scan. The unit-sum numbers below are reference limits rather than replacements for those rotations. The doublet theory has no tree charged-vector mixing; the expressions with a general $R$ above specify how a mixing correction would enter, without asserting that it is an independent tree parameter in our realisation.

At fixed left-handed interaction strength, the same benchmark increases the total width by $1+r$. The muon lifetime, however, defines the experimentally extracted Fermi constant. That increase cannot be treated as an independent discrepancy while using an unchanged lifetime-derived $G_F$ in the predicted rate. A rate analysis requires independent electroweak inputs and a consistent fit. Likewise, muons from pion decay carry production information. A model-level interpretation of $P_\mu^\pi\xi$ requires either a measured polarisation constraint or a calculation of pion decay including the right-handed quark current and the accessible neutrino spectrum.

\section{Statistical identifiability and polarisation control}
Within the benchmark, the normalised ideal positron density is
\begin{equation}
 f(x,c;a_\mu)=x^2\big[(3-2x)+a_\mu c(2x-1)\big],
 \qquad a_\mu=P_\mu\xi,
 \label{eq:density}
\end{equation}
on $0<x<1$ and $-1<c<1$. Its integral is one. The forward--backward asymmetry integrated over the full energy range is $A_{\rm FB}=a_\mu/6$. For $N$ independent accepted decays and known unit polarisation, the estimator $\widehat\xi=6\widehat A_{\rm FB}$ has variance $(36-\xi^2)/N$. Thus near the Standard Model point a nominal $Z$-standard-deviation separation of a deficit $D_\mu$ requires
\begin{equation}
 N_{\rm FB}\simeq\frac{35Z^2}{D_\mu^2}.
 \label{eq:fb}
\end{equation}
This is a transparent reference calculation. Event counts cannot generally be estimated by setting the uncertainty of a Michel parameter equal to $1/\sqrt N$ with unit coefficient.

Keeping the full energy and angular information improves this reference. The Fisher information per event for $a_\mu$ is
\begin{equation}
 I_a=\int_0^1 dx\int_{-1}^1 dc\,
 \frac{x^2c^2(2x-1)^2}{(3-2x)+a_\mu c(2x-1)}.
 \label{eq:fisher}
\end{equation}
Numerical integration at $a_\mu=1$ gives $I_a\simeq\IdealInformation$, with all other shape parameters held fixed. In this idealised, large-sample approximation,
\begin{equation}
 \sigma_a^2\simeq\frac1{NI_a},\qquad
 N_{\rm shape}\simeq\frac{Z^2}{I_aD_\mu^2}
 \quad(P_\mu=1\text{ known}).
 \label{eq:shape}
\end{equation}
The rank-one structure is explicit. With $\boldsymbol\theta=(\xi,P_\mu)$, the spectrum alone supplies
\begin{equation}
 F_{\rm spectrum}=NI_a
 \begin{pmatrix}P_\mu^2&P_\mu\xi\\P_\mu\xi&\xi^2\end{pmatrix},
 \qquad \det F_{\rm spectrum}=0.
 \label{eq:fishermatrix}
\end{equation}
Its null direction preserves $P_\mu\xi$: more events cannot distinguish a reduction in the source polarisation from the same reduction in $\xi$. The full-shape gain over the integrated asymmetry is $N_{\rm FB}/N_{\rm shape}=35I_a\simeq4.98$ at fixed local separation, while this degeneracy survives both analyses.

These are local Fisher separations. A discovery or exclusion analysis at the physical boundary $D_\mu\geq0$ must use the corresponding constrained likelihood and calibrate its test statistic; the equations do not provide an exact discovery probability or statistical power.

For $g_R=g_L$ and $M_1=80.4\,\mathrm{GeV}$, a heavy-boson mass of $1\,\mathrm{TeV}$ gives $D_\mu=\OneDeficit$. Equations~\eqref{eq:fb} and~\eqref{eq:shape} then give nominal five-standard-deviation samples of $\OneFBEvents$ and $\OneShapeEvents$, respectively. At $3\,\mathrm{TeV}$ the deficit is $\ThreeDeficit$ and the full-shape requirement is $\ThreeShapeEvents$ events. At $5\,\mathrm{TeV}$ the corresponding values are $\FiveDeficit$ and $\FiveShapeEvents$. These mass choices illustrate scaling and are not asserted to satisfy collider, flavour, or cosmological constraints. Such constraints must be evaluated for the same neutrino spectrum and couplings before identifying viable benchmarks.

The strong growth follows from $D_\mu\propto M_2^{-4}$ and hence $N\propto M_2^8$. Conversely, the statistical mass reach improves only as $N^{1/8}$ in this benchmark. A hundredfold increase in usable events improves that reach by approximately $1.78$ if no other limitation intervenes. We choose the reference sample by requiring a nominal five-standard-deviation reach at the upper mass $M_2=80\,\mathrm{TeV}$. The resulting event count is derived below from the full energy--angle distribution, rather than from a fixed assumed sample size. It is an ideal statistical lower bound for this observable with known unit polarisation, not an experimental exposure forecast.

An independent polarisation measurement is essential to the interpretation. Since the spectrum depends only on $a_\mu=P_\mu\xi$, its Fisher matrix in $(\xi,P_\mu)$ has rank one. With an independent Gaussian polarisation constraint of standard deviation $\sigma_P$, linear error propagation or inversion of the constrained Fisher matrix yields
\begin{equation}
 \sigma_\xi^2\simeq\frac1{P_\mu^2NI_a}
 +\frac{\xi^2}{P_\mu^2}\sigma_P^2.
 \label{eq:pol}
\end{equation}
Near unit polarisation and $\xi=1$, a nominal separation $Z$ consequently requires
\begin{equation}
 N\gtrsim\frac{Z^2}{I_a(D_\mu^2-Z^2\sigma_P^2)},
 \qquad \sigma_P<D_\mu/Z.
 \label{eq:floor}
\end{equation}
If the denominator is nonpositive, increasing the decay sample cannot achieve that separation within this treatment. Even with arbitrarily many events, the $1\,\mathrm{TeV}$ benchmark demands $\sigma_P<\OnePolarization$ for a nominal five-standard-deviation separation. The $3\,\mathrm{TeV}$ and $5\,\mathrm{TeV}$ benchmarks demand $\sigma_P<\ThreePolarization$ and $\sigma_P<\FivePolarization$, respectively. Finite statistics and other uncertainties require tighter control. These are absolute polarisation uncertainties, not established experimental capabilities.

\subsection{The eighty-TeV target and final-state polarimetry}
The target $M_2=80\,\mathrm{TeV}$ fixes the reference event sample and clarifies the distinction between the number of right-handed decays and the ability to identify them. Retaining the assumptions of Eq.~\eqref{eq:deficit}, one obtains
\begin{equation}
 \begin{aligned}
 \epsilon_R&\simeq1.01\times10^{-6},\qquad r\simeq1.02\times10^{-12},\\
 D_\mu&=\EightyDeficit.
 \end{aligned}
\end{equation}
For known unit polarisation and ideal acceptance, the local significance is $Z\simeq D_\mu\sqrt{NI_a}$. Setting $Z=5$ gives the minimum full-shape sample in this approximation,
\begin{equation}
 \begin{aligned}
 N_{80}&\equiv\frac{25}{I_aD_\mu^2}\bigg|_{M_2=80\,\mathrm{TeV}}\\
 &\simeq\EightyShapeEvents.
 \end{aligned}
 \label{eq:n80}
\end{equation}
This replaces $10^{18}$ by approximately $4.22\times10^7$ times as many ideal accepted decays. An integrated forward--backward analysis would instead require $\EightyFBEvents$ decays. The full-shape sample contains approximately $N_{80}r/(1+r)=4.31\times10^{13}$ right-handed-channel decays, but an energy and angular analysis without spin information cannot identify them individually. It extracts the small change in the full distribution against the fluctuations of the dominant Standard Model component. These counts apply to the unmixed, light-neutrino benchmark with unit light-state sums, not to every realisation of the model.

At $N=N_{80}$ the statistical uncertainty alone is $\sigma_\xi=D_\mu/5=\EightyPolarization$, so no uncertainty budget remains for source polarisation or detector effects. The independent absolute polarisation uncertainty must satisfy $\sigma_P<\EightyPolarization$ for any finite sample to attain the nominal five-standard-deviation separation. Equation~\eqref{eq:floor} gives, near unit polarisation,
\begin{equation}
 N\gtrsim\frac{N_{80}}{1-(5\sigma_P/D_\mu)^2}.
 \label{eq:n80pol}
\end{equation}
Consequently, $N_{80}$ is the statistical minimum reached as $\sigma_P\to0$; finite uncertainty increases it, and the requirement diverges as the polarisation floor is approached. Detector response and theoretical uncertainties must also be included before assigning an experimental reach.

Measuring final-state polarisation can in principle access different statistical information. For definiteness, in $\mu^-$ decay the massless tree-level Standard Model produces left-handed electrons, while the pure right-handed vector channel produces right-handed electrons. The charge-conjugate statement applies to positrons from $\mu^+$ decay. An ideal helicity measurement would therefore identify a component that is absent in the massless tree-level approximation. With efficiency $\varepsilon_h$, a truly background-free sample has expected signal $S=N\varepsilon_h r/(1+r)$, which has a different statistical scaling from a shape shift on top of a nonzero background. If the null hypothesis predicts exactly zero events, conventional Gaussian discovery significances do not apply; realistic backgrounds must be specified.

The physical Standard Model supplies wrong-helicity events. Electron-mass effects must be retained, and helicity-flip bremsstrahlung gives an inclusive right-handed-electron rate $\Gamma_R^{\rm rad}=\alpha\Gamma_0/(4\pi)$ in the small-electron-mass limit~\cite{Sehgal}. This is a fraction of order $5.8\times10^{-4}$ of the leading total rate, much larger than the benchmark right-handed fraction. Using it as an illustrative inclusive background with perfect helicity identification gives
\begin{equation}
 \frac{S}{\sqrt B}\simeq r\sqrt{\frac{N}{b}}
 \simeq2.75\times10^2\quad
 (N=N_{80},\ b=5.8\times10^{-4}).
\end{equation}
Here $N$ counts parent decays and full acceptance is assumed for comparison with the ideal sample in Eq.~\eqref{eq:n80}. This purely statistical estimate assumes an exactly known background and perfect helicity identification; it is not an optimised polarimetry bound or an experimental sensitivity. Energy, angle, and photon selections change both the background and the signal efficiency. In particular, the wrong-helicity radiative spectrum differs from the right-handed vector signal~\cite{Sehgal}. Endpoint selections and photon information therefore deserve a dedicated calculation with finite electron mass, resolution, and polarimeter analysing power.

For a selected signal efficiency $\varepsilon_s$ and a residual background probability $b$ per parent decay, a background-dominated counting estimate is $Z\simeq r\varepsilon_s\sqrt{N/b}$. A nominal five-standard-deviation separation therefore requires $N\gtrsim25b/(r^2\varepsilon_s^2)$ when only statistical fluctuations are retained. At eighty TeV, the illustrative inclusive background $b=5.8\times10^{-4}$ would give $N\gtrsim1.39\times10^{22}/\varepsilon_s^2$ parent decays. This is a conditional statistical requirement for a different observable, not a reduction of Eq.~\eqref{eq:n80} for the energy--angle analysis. An independent uncertainty on the background probability must also satisfy $\sigma_b<r\varepsilon_s/5\simeq2.04\times10^{-13}\varepsilon_s$; finite statistics and other uncertainties require tighter control. A realistic polarimetry study must determine whether any selected region meets both conditions. Simply replacing $\xi$ by another polarisation coefficient does not establish this improvement, and transverse polarisation does not automatically restore interference between orthogonal neutrino states.

\section{Reference spectrum and external consistency conditions}

We evaluate the selected texture for $M_{W_R}=5$, $10$, $20$, $40$ and $80\,\mathrm{TeV}$, with $M=v_R$, $v_L=246.220\,\mathrm{GeV}$, $g_L=g_R=0.652905$, $g_Y=0.357$ and $\kappa=0.05$. The quartic $\lambda$ is fixed by the exact light-scalar eigenvalue $m_h=125.25\,\mathrm{GeV}$. Gauge and Yukawa parameters are fixed-order reference inputs; a multiscale fit imposing running parity boundary conditions is not included. Quark running masses at $\mu=M_W$ and the central CKM matrix are taken from \texttt{flavio}~\cite{flavio}; charged-lepton pole masses are used at this order. The illustrative normal-ordering Dirac spectrum has $m_1=0.001\,\mathrm{eV}$, $\Delta m_{21}^2=7.42\times10^{-5}\,\mathrm{eV}^2$ and $\Delta m_{31}^2=2.517\times10^{-3}\,\mathrm{eV}^2$. Its sum is approximately $0.060\,\mathrm{eV}$.

For example, the $80\,\mathrm{TeV}$ reference has $v_R=245.059\,\mathrm{TeV}$, $M_{Z_2}=95.548\,\mathrm{TeV}$ and $M_H=126.886\,\mathrm{TeV}$. Its heavy up-type masses are approximately $(245.059,245.377,345.461)\,\mathrm{TeV}$, despite the degenerate bare mass $M$. The largest Yukawa singular value is $1.405$, $\lambda=0.13405$ and the light-heavy radial-scalar mixing angle is $1.87\times10^{-4}$. The nonzero CKM invariant, $J=3.05\times10^{-5}$, is retained.

The muon prediction uses the actual light blocks of $\mathbb K_{L,R}$ in Eq.~\eqref{eq:lightsums}. In the tree diagonal charged sector, $\mathcal C_{RR}/\mathcal C_{LL}=g_R^2M_W^2/(g_L^2M_{W_R}^2)$. Equation~\eqref{eq:deficit} then gives $D_\mu=5.22\times10^{-10}$ at $20\,\mathrm{TeV}$ and $2.04\times10^{-12}$ at $80\,\mathrm{TeV}$. The associated change in the muon-lifetime extraction is
\begin{equation}
 \frac{G_\mu}{G_{\rm cc}}=\sqrt{s_{eL}s_{\mu L}(1+r_{\rm light})},
 \qquad G_{\rm cc}\equiv\frac{g_L^2}{4\sqrt2M_W^2}.
\end{equation}
This distinguishes the measured lifetime input from the Lagrangian charged-current strength before an electroweak input-scheme fit~\cite{Antusch}. These are model predictions within the unmixed-vector approximation, not experimentally tagged event fractions.

The same diagonalisation gives tree shifts in electroweak and charged-lepton observables. At $80\,\mathrm{TeV}$, the light neutral mass shifts by $-4.51\times10^{-8}$ relative to the fixed-coupling, decoupled reference, and the charged-lepton $Z_1$ partial-width coupling factors shift by about $4\times10^{-7}$. These are diagnostics before input-parameter countershifts and oblique corrections. Tree $\mu\to3e$ exchange vanishes in the aligned charged-lepton sector. For $\mu\to e\gamma$ the unmixed charged-vector calculation retains all six neutrino states and the subtracted loop function $F(x)-F(0)$~\cite{Antusch}; light-mass and heavy-state effects therefore obey the same GIM sums. This contribution gives branching fractions $4.45\times10^{-41}$ and $1.74\times10^{-43}$ at $20$ and $80\,\mathrm{TeV}$, respectively, for the stated illustrative neutrino inputs, far below the MEG~II reference limit $1.5\times10^{-13}$ at 90\% confidence~\cite{MEGII}. It is distinct from the tree zero and is not obtained by importing a heavy-Majorana-neutrino constraint into this Dirac branch.

Direct searches must likewise use this spectrum. With light invisible Dirac partners, the relevant charged-vector channel is $W_R\to\ell\nu_R$, rather than the heavy-neutrino cascade used in $\ell\ell jj$ searches. Neglecting final-state masses and closed heavy thresholds, our rotations give
\begin{equation}
 \frac{\Gamma_{W_R}}{M_{W_R}}\simeq0.0296,\qquad
 \mathcal B(W_R\to e\nu_R,\mu\nu_R)\simeq0.191.
\end{equation}
In a narrow-width rate comparison the light-quark production weights and this branching fraction give a rate at least approximately $1.13$ times the SSM reference, within the stated massless parton approximation. The corresponding light-neutrino CMS search excludes the SSM reference below $5.7\,\mathrm{TeV}$~\cite{CMSWprime}. This comparison identifies an applicable and restrictive search; it is not a detector recast or a new LR exclusion limit. Width-dependent off-shell tails, acceptance, neutral-vector searches and other channels must be evaluated before assigning its likelihood. In particular the five-TeV point is an illustrative calculation, not an asserted allowed benchmark.

\section{Thermal history and the parity constraint}
Light Dirac neutrinos introduce an independent restriction on the common spectrum. Assume that all three right-handed species were initially thermal, that they decouple after the heavy LR states have left the bath, and that no subsequent exotic entropy release dilutes them. Entropy conservation then gives~\cite{Luo}
\begin{equation}
 \Delta N_{\rm eff}=3\left[\frac{g_{*s}(T_{\nu_L\rm dec})}
 {g_{*s}(T_{\nu_R\rm dec})}\right]^{4/3}
 \geq3\left(\frac{10.75}{106.75}\right)^{4/3}=0.1405.
 \label{eq:nefffloor}
\end{equation}
The inequality is an entropy-counting lower bound, not a calculation of the decoupling temperature. Any later decoupling below SM mass thresholds increases the contribution. Neither an arbitrary choice of a small abundance nor a larger right-handed mass can remove this floor within the specified initially thermal history.

As a concrete cosmological comparison, the ACT DR6 analysis quotes $N_{\rm eff}=2.86\pm0.13$ and a one-tail 95\% upper value $3.08$ for its P-ACT-LB combination in the free-streaming extension of the baseline cosmology~\cite{ACT}. Adding Eq.~\eqref{eq:nefffloor} to the reference $3.044$ gives $N_{\rm eff}\geq3.1845$, above that quoted limit. Thus this particular undiluted thermal branch is disfavoured throughout the reference scan. This is conditional on the thermal history, cosmological model and dataset combination. Low reheating, entropy dilution or a different neutrino realisation require separate calculations; they are not implicit loopholes used to label the present points viable. A full cosmological fit must also use the chosen neutrino mass spectrum and perturbation treatment, rather than simply append a universal bound on $M_{W_R}$.

For strong CP, the real doublet vacuum and Hermitian singlet masses give
\begin{equation}
 \det\mathcal M_f=(-1)^3\left(\frac{v_Lv_R}{2}\right)^3
 |\det Y_f|^2,\qquad
 \arg\det(\mathcal M_u\mathcal M_d)=0.
\end{equation}
This establishes the tree statement even with the CKM phase. It does not establish an all-order neutron-EDM prediction. To examine the leading mass-phase structures, define $A_f^a=(Y_f)_{ia}(Y_f)^*_{ja}$ and $B_f^a=(Y_f)_{ia}(Y_f^{-1})_{aj}$ without summing $a$. The leading structures discussed in the recent universal-seesaw analysis~\cite{Banno} include
\begin{equation}
 \operatorname{Im}\operatorname{Tr}([A_u^1,A_u^2]A_u^3),\qquad
 \operatorname{Im}\operatorname{Tr}(A_u^aA_u^bB_d^c),\qquad
 \operatorname{Im}\operatorname{Tr}(A_d^aA_d^bB_u^c).
\end{equation}
In Eq.~\eqref{eq:alignment}, $A_f^a=y_{fa}^2P_f^a$ and $B_f^a=P_f^a$, with orthogonal same-sector Hermitian projectors. The commutators vanish; the mixed traces reduce to real traces of two projectors. These leading invariants therefore vanish analytically, and the calculation checks that cancellation without setting the CKM phase to zero. A generic singlet flavour texture would not share this protection. The general radiative analysis also contains heavy-quark threshold effects that a light-quark determinant alone does not compute.

For degenerate bare singlet masses the surviving CKM contribution can be organised through the much smaller Jarlskog structure. The scaling estimate of Ref.~\cite{Hisano} is
\begin{equation}
 \delta\bar\theta_{\rm CKM}\sim
 \frac{Jf_{\rm CKM}}{(16\pi^2)^2}\frac{(v_R/\sqrt2)^2}{M^2}
 \frac{\displaystyle\prod_{i<j}(m_{u_j}-m_{u_i})
 \prod_{i<j}(m_{d_j}-m_{d_i})}{(v_L/\sqrt2)^6}.
\end{equation}
Here $f_{\rm CKM}$ is an uncomputed dimensionless loop function; this expression is an order estimate in the degenerate-mass limit, not a substitute for threshold matching at the exact spectrum. Its coefficient is $1.75\times10^{-19}$ for our reference inputs and $M=v_R$, independently of the overall scale along this trajectory. We record it separately and leave the neutron-EDM prediction unevaluated. Alignment and mass degeneracy are boundary choices whose evolution must also be examined. The experimental requirement remains $|d_n|<1.8\times10^{-26}\,e\,\mathrm{cm}$ at 90\% confidence~\cite{nEDM}. A final likelihood must include radiative mass phases, quark electric and chromoelectric dipoles, the relevant thresholds and hadronic uncertainties.

\section{Experimental response and complementary charged-current tests}
The statistical requirements derived above concern an ideal decay density. A common model fit instead requires a prediction for the measured variables, with the production process and detector response included. These enter the likelihood as physical nuisance directions rather than an overall rescaling of an ideal event total.

A projection for PSI should fold the calculated distributions into an explicit experimental response rather than rescale a beam rate. A normalised signal density in reconstructed variables $y$ has the form
\begin{equation}
 p(y\mid\vartheta,\nu)=\frac1{\mathcal N(\vartheta,\nu)}
 \int dx\,dc\;\mathcal R(y\mid x,c;\nu)
 \mathcal A(x,c;\nu)\frac{d^2\Gamma(\vartheta)}{dx\,dc},
\end{equation}
where $\vartheta$ denotes model parameters, $\nu$ denotes nuisance parameters, $\mathcal A$ is acceptance and selection efficiency, and $\mathcal R$ is the reconstruction response. Background components and auxiliary calibration likelihoods must be supplied separately. Beam flux becomes an event sample only after stopping efficiency, acceptance, readout, selection, and live time are specified.

The principal nuisance directions include initial polarisation, spin transport, target depolarisation, angular acceptance, energy calibration, and positron interactions in material. An uncertainty that rescales the spin-dependent term is particularly dangerous because it imitates the benchmark signal directly. The HIMB science case discusses possible reductions of target and detector uncertainties using a cooled beam and a thin target for measurements of $\rho$ and $\delta$~\cite{HIMB}; it supplies no substitute for a polarisation constraint in the pure-vector benchmark. A rare-decay search sensitivity is likewise not a precision on a Michel coefficient.

In beta decay, a low-energy operator with a left-handed neutrino and a right-handed quark current,
\begin{equation}
 \mathcal O_{VR}=(\bar e\gamma_\alpha P_L\nu)
 (\bar u\gamma^\alpha P_R d),
\end{equation}
can interfere with the Standard Model amplitude. In a left--right gauge model, charged-boson mixing provides one origin of this operator. Its coefficient must be distinguished from that of the operator with both right-handed leptonic and quark currents, whose massless-neutrino final state is orthogonal to the Standard Model one. The interference-sensitive coefficient can affect rates and correlations linearly, subject to hadronic and electroweak input uncertainties~\cite{Alioli,Cirigliano}. Schematically, the mass suppression $(M_1/M_2)^2$ is of order $10^{-6}$ for eighty TeV; a mixing-induced coefficient also carries the appropriate symmetry-breaking and flavor factors. This observation motivates a complementary analysis, but does not by itself demonstrate an eighty-TeV experimental reach. The useful comparison is between fully matched observable coefficients, not between nominal muon, beta-decay, and kaon event totals.

In the specified doublet model this mixing-induced beta-decay coefficient vanishes at tree level with the charged-vector mixing. A nonzero value must be computed at the corresponding radiative order or derived in an explicitly different scalar realisation. This is why the interference advantage of a possible observable cannot be assumed without matching it to the chosen spectrum.

\section{Conclusions}
The parity-based alternative to invisible axions gives a motivation for investigating right-handed weak currents, but it does not specify the neutrino masses or guarantee an observable signal in ordinary muon decay. For the open, massless Dirac channel with negligible charged-boson mixing, the right-handed amplitude populates an orthogonal neutrino helicity sector. The Michel deficit therefore scales as $M_{W_R}^{-4}$ and the ideal event requirement as $M_{W_R}^{8}$.

The full energy--angle distribution improves the statistical information over an integrated asymmetry while retaining an exact degeneracy between $P_\mu$ and $\xi$. In the equal-coupling, unit-sum benchmark, the minimum ideal accepted sample for a nominal five-standard-deviation reach at $80\,\mathrm{TeV}$ is $N_{80}=\EightyShapeEvents$, which we adopt as the reference event count. This minimum assumes known unit polarisation. Any finite independent polarisation uncertainty increases the count according to Eq.~\eqref{eq:n80pol}, and an absolute uncertainty of $\EightyPolarization$ or larger precludes that separation in this treatment. Daughter-helicity measurements offer a different statistical requirement but demand control of their Standard Model background. They deserve a differential calculation, including finite electron mass, helicity-flip radiation and polarimeter response; their potential cannot be inferred from a background-free massless approximation alone.

The explicit universal-seesaw example makes the light-state norms and strong-CP assumptions calculable. Its initially thermal, undiluted light-right-handed-neutrino history is disfavoured under the cosmological comparison specified above. No globally viable region or detector-specific discovery reach is established here. Further progress requires a consistent thermal history, the radiative corrections relevant to the chosen hierarchy, and a profiled experimental likelihood with independent polarisation information. A future Michel deviation would test the charged current; identifying the mechanism of strong-CP conservation would require additional evidence.

\appendix
\section{Symmetry breaking and the gauge spectrum}
\label{app:lrbreaking}
The two scalar doublets have components $\chi_A=(\chi_A^+,\chi_A^0)^T$, with $\langle\chi_A^0\rangle=v_A/\sqrt2$. The lower component of $\chi_R$ has $T_R^3=-1/2$ and $t_{BL}=1/2$. Its expectation value is therefore neutral under $Y=T_R^3+t_{BL}$ and breaks the right-handed gauge factors to hypercharge. The subsequent left-handed expectation value leaves $Q_{\rm em}=T_L^3+Y$ unbroken:
\begin{equation}
 SU(2)_L\times SU(2)_R\times U(1)_{B-L}
 \xrightarrow{\ v_R\ }SU(2)_L\times U(1)_Y
 \xrightarrow{\ v_L\ }U(1)_{\rm em}.
 \label{eq:appbreaking}
\end{equation}
This ordered description is useful for $v_R\gg v_L$; the mass matrix in Eq.~\eqref{eq:exactneutral} retains both expectation values simultaneously.

The vector masses follow from $|D_\mu\chi_L|^2+|D_\mu\chi_R|^2$. Because no scalar transforms as a doublet under both weak groups, there is no tree charged mass term connecting $W_L$ to $W_R$. Consequently
\begin{equation}
 M_{W_L}^2=\frac{g_L^2v_L^2}{4},\qquad
 M_{W_R}^2=\frac{g_R^2v_R^2}{4}.
\end{equation}
This statement is specific to the doublet-only scalar content. A bidoublet $\Phi\sim(1,2,2,0)$ permits both direct ordinary-fermion Yukawa masses and a tree charged-vector mixing term; adding it changes the model rather than merely changing the notation for the same benchmark.

To leading order in $v_L/v_R$, write $g_{RB}=\sqrt{g_R^2+g_B^2}$. The orthogonal neutral combinations are
\begin{equation}
 B_Y=\frac{g_BW_R^3+g_RX}{g_{RB}},\qquad
 Z_R=\frac{g_RW_R^3-g_BX}{g_{RB}},\qquad
 g_Y=\frac{g_Rg_B}{g_{RB}}.
\end{equation}
Substitution into the original interaction yields the hypercharge vertex $g_YYB_Y$ and the heavy-neutral vertex
\begin{equation}
 Z_{R\mu}\bar f\gamma^\mu
 \frac{g_R^2T_R^3-g_B^2t_{BL}}{g_{RB}}f.
\end{equation}
The second expression is understood separately on the two chiral representations. It gives different charged-lepton couplings even though $B-L$ itself is vectorial. At this order,
\begin{equation}
 M_{Z_R}^2=\frac{g_{RB}^2v_R^2}{4},\qquad
 \frac{M_{Z_R}}{M_{W_R}}=\frac{g_{RB}}{g_R}.
\end{equation}
The two heavy masses are therefore correlated. After the left-handed breaking, the massless photon obeys
\begin{equation}
 A_\mu=\frac{e}{g_L}W_{L\mu}^3+
 \frac{e}{g_R}W_{R\mu}^3+\frac{e}{g_B}X_\mu,\qquad
 \frac1{e^2}=\frac1{g_L^2}+\frac1{g_R^2}+\frac1{g_B^2}.
\end{equation}
The normalisation assumes canonical gauge kinetic terms. Finite $v_L/v_R$ mixes the two massive neutral states; the exact eigenstates $Z_1,Z_2$, rather than an isolated gauge eigenstate, enter low-energy matching.

The scalar spectrum also follows from the specified potential. Two complex doublets contain eight real fields. Six become Goldstone modes of the six massive gauge bosons, leaving two neutral CP-even scalars. Writing $\chi_A^0=(v_A+h_A+ia_A)/\sqrt2$ and choosing $h=\cos\theta_h h_L-\sin\theta_h h_R$, $H=\sin\theta_h h_L+\cos\theta_h h_R$, one obtains
\begin{align}
 m_{h,H}^2&=\lambda(v_L^2+v_R^2)
 \mp\sqrt{\lambda^2(v_R^2-v_L^2)^2+\kappa^2v_L^2v_R^2},\\
 \tan(2\theta_h)&=\frac{\kappa v_Lv_R}{\lambda(v_R^2-v_L^2)}.
\end{align}
The angle is chosen on the branch with $h$ predominantly $h_L$ for a hierarchical vacuum. There is no physical charged Higgs boson in this scalar content, although charged Goldstone diagrams remain necessary in covariant-gauge loop calculations.

\section{Universal seesaw masses and flavour rotations}
\label{app:lrmasses}
Without a bidoublet, the ordinary doublets cannot acquire a renormalisable Dirac mass directly from $\chi_L$ or $\chi_R$ alone. The universal seesaw supplies a gauge-invariant route through vector-like weak singlets. For example, $\bar Q_LY_d\chi_LD_R$, $\bar Q_RY_d\chi_RD_L$ and $\bar D_LM_DD_R$ connect the light left and right quarks through the heavy sector. The adjective vector-like means that $F_L$ and $F_R$ have the same gauge representation, allowing a bare Dirac mass. It does not mean that the physical light-heavy mixtures have universal weak couplings~\cite{Dcruz}.

For any charge sector, set $A_f=Y_fv_L/\sqrt2$ and $B_f=Y_f^\dagger v_R/\sqrt2$. The mass matrix is $\mathcal M_f=(\begin{smallmatrix}0&A_f\\B_f&M_F\end{smallmatrix})$. When both $A_fM_F^{-1}$ and $M_F^{-1}B_f$ are small in norm, eliminating the heavy fields gives the leading light matrix
\begin{equation}
 m_f^{\rm eff}=-A_fM_F^{-1}B_f
 =-\frac{v_Lv_R}{2}Y_fM_F^{-1}Y_f^\dagger.
 \label{eq:appseesaw}
\end{equation}
Its dimension is a mass. The approximation requires a hierarchy of mixing matrices, not merely a heavy gauge boson. In particular, it can fail in the top sector of the reference spectrum.

The aligned texture reduces each generation to a real block $\mathcal M_i=(\begin{smallmatrix}0&a_i\\b_i&M\end{smallmatrix})$. Its masses are singular values, rather than signed eigenvalues of this generally nonsymmetric matrix. Defining $T_i=M^2+a_i^2+b_i^2$, they satisfy
\begin{equation}
 m_{i,\ell/h}^2=\frac12\left[T_i\mp\sqrt{T_i^2-4a_i^2b_i^2}\right],
 \qquad m_{i,\ell}m_{i,h}=|a_ib_i|.
 \label{eq:appsingular}
\end{equation}
For $a_i\ll\sqrt{M^2+b_i^2}$, one finds $m_{i,\ell}\simeq|a_ib_i|/\sqrt{M^2+b_i^2}$ and $m_{i,h}\simeq\sqrt{M^2+b_i^2}$. Only with the further condition $b_i\ll M$ does this become the familiar $|a_ib_i|/M$. These relations explain why degenerate bare singlet masses do not imply degenerate physical heavy fermions.

The exact rotations $U_{fL}^\dagger\mathcal M_fU_{fR}=\widehat m_f$ must be applied to interaction generators as well as to mass terms. Since only the ordinary weak doublets carry charged weak generators, the complete quark and lepton vertices contain
\begin{equation}
 \mathbb V_A=U_{uA}^\dagger\Pi U_{dA},\qquad
 \mathbb K_A=U_{eA}^\dagger\Pi U_{\nu A},\qquad
 \Pi=\operatorname{diag}(\mathbf1_3,\mathbf0_3).
\end{equation}
Their light blocks are generally nonunitary because part of the doublet norm resides in heavy states. Neutral vertices instead contain $U_{fA}^\dagger T_AU_{fA}$. A generator proportional to the identity remains diagonal under any unitary rotation, but the ordinary doublets and the extra singlets have different weak generators. Generic light-heavy mixing can therefore induce flavour-changing neutral couplings. The aligned matrices selected in the main text make the light-light neutral vertices diagonal; this is a property of that texture and does not follow from parity alone.

The same construction can generate Dirac neutrino masses, but a gauge-singlet $N$ also admits Majorana terms unless an additional symmetry forbids them. The assumed lepton triality assigns charge one modulo three to each lepton and to $E,N$, and zero to scalars. A Dirac bilinear has net charge zero whereas a Majorana bilinear has charge two. Within the stated theory this preserves the Dirac spectrum. The light right-handed neutrinos then remain kinematically available in muon decay, even when their charged mediator is heavy. A triplet model with heavy Majorana states would have different final states, loop sums and direct-search constraints.

\section{Charged-current matching and final helicities}
The coefficients in Eq.~\eqref{eq:chargedmatching} have mass dimension minus two. In the unmixed limit they are $\mathcal C_{LL}=g_L^2/(2M_W^2)$ and $\mathcal C_{RR}=g_R^2/(2M_{W_R}^2)$. Expanding the currents for an accessible Dirac pair gives
\begin{equation}
 \mathcal M_{ij}\propto\sum_{A=L,R}\mathcal C_{AA}K^A_{ei}K^{A*}_{\mu j}
 [\bar u_e\gamma^\alpha P_Av_i]
 [\bar u_j\gamma_\alpha P_Au_\mu].
\end{equation}
The unobserved-neutrino sum removes the interference between the two terms when their masses are neglected. Summing the allowed pairs gives $r_{\rm light}$ in Eq.~\eqref{eq:lightsums}. The rate normalisation and the sign reversal of the spin-dependent term then give Eq.~\eqref{eq:deficit}. Measuring the daughter spin can separate final electron helicities, but cannot undo orthogonality in an unobserved neutrino state. The lifetime extraction must use the same charged-current input convention as the angular prediction.

\end{document}